\documentclass[aps,physrev,twocolumn,groupedaddress,superscriptaddress]{revtex4-2}

\usepackage{amssymb,mathrsfs}
\usepackage{amsmath}
\usepackage{graphicx}
\usepackage{xcolor}
\usepackage[utf8]{inputenc}
\usepackage[T1]{fontenc}
\usepackage[hidelinks]{hyperref}
\usepackage{flushend}
\usepackage{float}

\begin{document}

\title{A New Framework for Derivative Structure Enumeration via Translation Quotient Structures}
\author{Xueyuan Wang}
\affiliation{School of Mathematical Sciences, Beijing Normal University, Beijing 100875, China}

\author{Xiaoyi Nie}
\affiliation{School of Mathematical Sciences, Beijing Normal University, Beijing 100875, China}

\author{Yuru Jia}
\affiliation{School of Mathematical Sciences, Beijing Normal University, Beijing 100875, China}

\author{Bangkai Zhu}
\affiliation{Institute of Applied Physics and Computational Mathematics, National Key Laboratory of Computational Physics, Beijing 100088, China}

\author{Xingyu Gao}
\email[Contact author: ]{gao_xingyu@iapcm.ac.cn}
\affiliation{Institute of Applied Physics and Computational Mathematics, National Key Laboratory of Computational Physics, Beijing 100088, China}

\author{Huajie Chen}
\email[Contact author: ]{chen.huajie@bnu.edu.cn}
\affiliation{School of Mathematical Sciences, Beijing Normal University, Beijing 100875, China}

\author{Haifeng Song}
\email[Contact author: ]{song_haifeng@iapcm.ac.cn}
\affiliation{Institute of Applied Physics and Computational Mathematics, National Key Laboratory of Computational Physics, Beijing 100088, China}
\affiliation{School of Mathematical Sciences, Beijing Normal University, Beijing 100875, China}

\begin{abstract}
Derivative structure enumeration plays an important role in the study of atomic ordering, phase stability, and physical properties in crystals.
However, the computational cost of complete enumeration grows rapidly with primitive cell size and the number of atomic species.
For this task, most existing algorithms follow a common framework, first identifying inequivalent superlattices and then enumerating symmetry-inequivalent occupations on each.
This approach requires examining the symmetries of every inequivalent superlattice.
Here we propose a new framework for derivative structure enumeration via translation quotient structures.
Starting from the relatively few structures shared by many inequivalent superlattices, this framework treats translations and point group operations independently and supports different pairing strategies for generating all inequivalent derivative structures.
Adopting one such strategy, we develop an occupation-first algorithm that achieves speedups approaching three orders of magnitude over enumlib.
We combine this algorithm with a cluster expansion model to enumerate and screen the full set of over five trillion inequivalent fcc-based Au--Cu configurations with up to 40~sites per primitive cell.
This search for low-energy configurations across compositions identifies all five ordered structures in the phase diagram, an experimentally observed metastable structure, and candidates for the disordered solid solution.
Our framework thus enables the systematic exploration of larger configuration spaces, providing a broader range of candidate structures for phase stability studies, property screening, and machine learning.
\end{abstract}
\maketitle

For a given parent lattice and composition, differences in atomic arrangement can alter local
coordination and bonding environments and thereby affect the energy and physical properties of
the crystal~\cite{Lu1992,IntroOA098}.
To search for stable and metastable phases or to screen materials for specific properties, one
can systematically generate periodic patterns of site occupation on this lattice by enumerating
derivative structures.
The energies and relevant properties of these configurations can then be evaluated using
first-principles calculations or surrogate
models~\cite{IntroOA077,IntroOA249,Predith2008,IntroOA242}.
Comparing configurations at fixed composition can reveal how energy and physical properties vary
with atomic order~\cite{IntroOA242,IntroOA332}, whereas comparing formation energies across
compositions helps assess phase stability and predict ordered ground
states~\cite{Hart2001,IntroOA175}.
Screening for target properties can also identify candidate materials for further simulation and
experimental validation~\cite{IntroOA012,IntroOA379}.
Omitting key configurations during candidate generation can affect assessments of phase
stability~\cite{IntroOA083,IntroOA234} and predictions of ground-state
structures~\cite{IntroOA067}.
Materials with the desired properties may also be overlooked~\cite{Graf2005}.
For a given parent lattice, primitive cell size, and set of allowed compositions, complete
enumeration of derivative structures generates exactly one representative of each symmetry
equivalence class, thereby avoiding both omissions and symmetry-related
duplicates~\cite{Hart2008,Hart2012,Shinohara2020}.

Describing long-period ordered structures~\cite{IntroOA245} or low concentrations of point
defects~\cite{Hart2012} often requires larger periodic cells, whereas studies of atomic order in
multicomponent alloys must consider how a larger number of atomic species can be arranged on the
lattice~\cite{IntroOA234}.
The number of possible atomic arrangements grows rapidly as the number of sites per cell or the
number of atomic species increases~\cite{Morgan2017,Lian2022}.
Even after symmetry reduction, the number of inequivalent configurations can remain very
large~\cite{IntroOA022,IntroOA068,Prayogo2022}.
Enumerating these configurations provides candidate structures in the search for stable and
metastable phases and could also supply training samples for crystal generative
models~\cite{Merchant2023,Yang2024UniMat}.
In inverse materials design, such models can use target properties to guide the generation of
candidate crystal structures~\cite{Zeni2025,Cao2025}.
Their performance may depend on the size of the training set~\cite{Zeni2025} and the
compositions and structure types it covers~\cite{Antunes2024}.
For disordered alloys, the distribution of chemical short-range order parameters at fixed
composition may also affect model performance~\cite{Yong2024}.
Selecting representative configurations with different local atomic environments from the
enumerated set could further diversify the training data for these models.
Enumerated configurations labeled with first-principles data have also been used to train or
fine-tune machine-learned interatomic potentials applicable across a range of
compositions~\cite{IntroOA038,Gubaev2023,Zhou2026HEA}.
Models such as machine-learned interatomic potentials and cluster expansions reduce the cost of
energy evaluation per configuration~\cite{IntroOA245,IntroOA068}, enabling systematic searches
over larger configuration spaces~\cite{IntroOA242,IntroOA234} and making derivative structure
enumeration a potential computational hotspot at the outset of such searches~\cite{IntroOA234}.
To extend the search for stable and metastable phases and to provide a wider range of
configurations from which to select training samples, we therefore ask how to enumerate all
symmetry-inequivalent derivative structures efficiently.

An early algorithm for derivative structure enumeration was developed by Ferreira, Wei, and Zunger~\cite{Ferreira1991}.
Hart and Forcade~\cite{Hart2008,Hart2009} later introduced a general algorithm for this problem.
Their algorithm and almost all subsequent methods follow a common framework, first identifying inequivalent superlattices and then enumerating symmetry-inequivalent occupations on each~\cite{Hart2012,Morgan2017,Angqvist2019,Shinohara2020,Puchala2023,Taylor2026}.
Various combinatorial algorithms have been developed to accelerate the enumeration of occupations on a given superlattice~\cite{GrauCrespo2007,Mustapha2013,Okhotnikov2016,Lian2020,Lian2022,Prayogo2022}.
Furthermore, some methods exploit relationships between inequivalent superlattices to speed up enumeration by reusing computational results~\cite{Hart2008,Shinohara2020,Taylor2026}.
Within this framework, however, the enumeration of symmetry-inequivalent occupations still depends on the inequivalent superlattices identified at the outset and thus requires examining the symmetries of each.
This raises a natural question: Must derivative structure enumeration start from inequivalent superlattices?

This paper proposes a new framework for derivative structure enumeration via translation quotient structures.
The key observation is that many inequivalent superlattices share a relatively small number of translation quotient structures.
Starting from these shared structures, we decompose each configuration into two components, an occupation and an instantiation.
This decomposition allows us to treat translations and point group operations independently.
Then, enumerating inequivalent pairings from either component or both with suitable combinatorial methods, we obtain one representative per equivalence class.
Within this framework, we develop an occupation-first algorithm that generates and reduces occupations only once per translation quotient structure, independently of any particular superlattice.
Compared with enumlib~\cite{Hart2008,Morgan2017,Enumlib}, a widely used implementation of the conventional framework, our algorithm achieves speedups approaching three orders of magnitude, making complete enumeration practical with more sites per primitive cell or more atomic species.

Consider a three-dimensional parent lattice $L=A\mathbb Z^3$ ($A$ is the basis matrix), with each site occupied by one of $k$ atomic species. A periodic configuration can be represented by a function $c:\mathbb Z^3\to\mathcal C=\{1,\ldots,k\}$, where $c(\mathbf m)$ labels the species at $A\mathbf m$. The periodicity of $c$ is characterized by its translation subgroup
\begin{equation}
    \mathcal{T}_c=\{\mathbf t\in\mathbb Z^3:c(\mathbf m+\mathbf t)=c(\mathbf m),\ \forall\mathbf m\in\mathbb Z^3\},
    \label{eq:period-group}
\end{equation}
whose index $n=[\mathbb Z^3:\mathcal{T}_c]$ gives the number of sites in a primitive cell. For a fixed primitive cell size $n$, let $\mathscr C_n$ be the set of such configurations with species counts $\mathbf a\in\mathcal N$, where $\mathcal N\subseteq\{\mathbf a\in\mathbb Z_{\ge0}^{k}:\sum_{i=1}^{k}a_i=n\}$ specifies the allowed compositions. To identify equivalent configurations, we consider translations of the parent lattice and its point group $\mathcal P=\{U\in\mathrm{GL}(3,\mathbb Z):U^{\mathsf T}A^{\mathsf T}AU=A^{\mathsf T}A\}$. Two configurations $c_1,c_2\in\mathscr C_n$ are equivalent ($c_1\sim c_2$) if and only if there exist $\mathbf t\in\mathbb Z^3$ and $U\in\mathcal P$ such that
\begin{equation}
    c_2(\mathbf m)=c_1\!\left(U^{-1}(\mathbf m-\mathbf t)\right),
    \qquad \forall\mathbf m\in\mathbb Z^3.
    \label{eq:configuration-equivalence}
\end{equation}
Our goal is to generate exactly one representative of each equivalence class in $\mathscr S_n=\mathscr C_n/{\sim}$.

\begin{figure}[t!]
    \centering
    \makeatletter
    \ifdefined\Gread@transgroupfalse
      \let\Gread@transgrouptrue\Gread@transgroupfalse
    \fi
    \makeatother
    \includegraphics[width=\columnwidth]{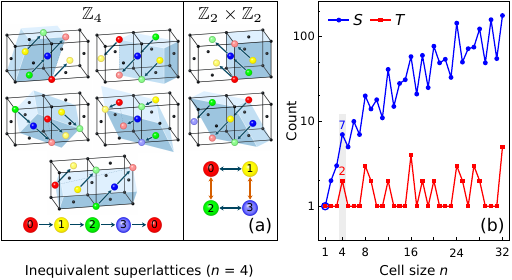}
    \caption{Shared translation quotient structures on the FCC lattice. (a) At $n=4$, there are seven inequivalent superlattices but only two such structures. Colors distinguish position classes, pale spheres denote periodic images, and shading indicates supercells. Arrows show how translations permute all classes. (b) Counts of inequivalent superlattices $S$ and translation quotient structures $T$ versus cell size $n$.}
    \label{fig:periodic-translation-types}
\end{figure}

For any configuration $c\in\mathscr C_n$, the translations in $\mathcal{T}_c$ partition all sites of the parent lattice into $n$ position classes, corresponding to the cosets of $\mathcal{T}_c$ in $\mathbb Z^3$. The spatial realization of these classes is uniquely determined by the superlattice $A\mathcal{T}_c$. Instead of starting from inequivalent superlattices, we focus on the relationships among the position classes. Notice that each lattice translation permutes all $n$ position classes, and a composition of translations induces the corresponding composition of permutations. We therefore say that two configurations share the same \emph{translation quotient structure} if their position classes can be paired one to one so that, for every lattice translation on either side, there is a translation on the other that preserves the pairing. Mathematically, this structure is characterized by the isomorphism class of the quotient $\mathbb Z^3/\mathcal{T}_c$, an abelian group of order $n$ generated by at most three elements. Lattice translations and point group operations preserve this isomorphism class, making the translation quotient structure an invariant of configuration equivalence. As shown in Fig.~\ref{fig:periodic-translation-types}(a), inequivalent superlattices can share the same translation quotient structure. Before imposing composition constraints, we represent all such structures by a set $\mathcal G_n$ of quotient groups, one per isomorphism class.
If $n=\prod_{p\mid n}p^{e_p}$, the number of translation quotient structures is
\begin{equation}
    T(n)=|\mathcal G_n|=\prod_{p\mid n}
    \left\lfloor\frac{e_p^2+6e_p+12}{12}\right\rfloor ,
    \label{eq:translation-structure-count}
\end{equation}
which satisfies $T(n)=n^{o(1)}$ as $n\to\infty$. For large $n$, $T$ is much smaller than the number $S$ of inequivalent superlattices [Fig.~\ref{fig:periodic-translation-types}(b)].

To represent all configurations in $\mathscr C_n$, we start from just the $T$ groups in $\mathcal G_n$. Notice that for any such group $G$, the $n$ position classes in each spatial realization can be identified with the elements of $G$, and all sites in a given class are occupied by the same species. We can therefore define an occupation map $\ell:G\to\mathcal C$ before specifying a particular spatial realization, with $\ell(g)$ denoting the species label for class $g$. To realize this occupation on the parent lattice, we need only choose an instantiation map $f:\mathbb Z^3\to G$, where $f(\mathbf m)$ denotes the element of $G$ corresponding to the position class of $A\mathbf m$.
This yields the following decomposition of $c$
\begin{equation}
    \mathbb Z^3\xrightarrow{\ f\ }G\xrightarrow{\ \ell\ }\mathcal C,
    \qquad c=\ell\circ f.
    \label{eq:configuration-decomposition}
\end{equation}
Since the position classes in any spatial realization form a quotient group isomorphic to $G$, each choice of isomorphism determines a distinct surjective homomorphism $f$. To construct all configurations sharing this translation quotient structure, we therefore consider the set $\mathcal{F}_G$ of all such instantiations. For any $f\in \mathcal{F}_G$, an occupation $\ell$ yields a configuration with primitive cell size $n$ if and only if $\ell$ has no nonzero period in $G$. Let $\mathcal L_G$ denote the set of such occupations with compositions in $\mathcal N$. Combining these instantiations and occupations for each $G$, we obtain all target configurations,
\begin{equation}
    \mathscr C_n=\bigsqcup_{G\in\mathcal G_n}
    \{\ell\circ f:\ell\in\mathcal L_G,\ f\in \mathcal{F}_G\}.
    \label{eq:all-configurations-representation}
\end{equation}

\begin{figure}[t!]
    \centering
    \includegraphics[width=\columnwidth]{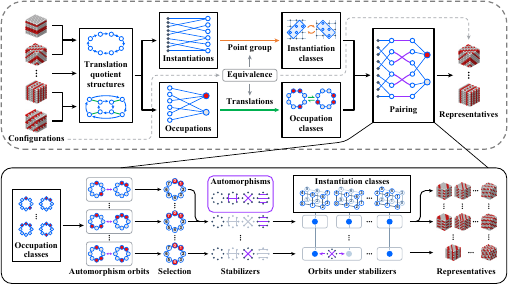}
    \caption{Schematic illustration of derivative structure enumeration via translation quotient structures. The upper section depicts the overall framework, whereas the lower section shows how our occupation-first algorithm carries out the pairing step.}
    \label{fig:configuration-enumeration}
\end{figure}

To obtain $\mathscr S_n$ from $\mathscr C_n$, we now turn to the equivalence relation $\sim$ induced by lattice translations and point group operations.
Since $c=\ell\circ f$ and $f$ is a homomorphism, we find that any lattice translation $\mathbf t$ can be realized as a shift of $\ell$ by $f(\mathbf t)$ while keeping $f$ fixed. Any point group operation $U$ can be realized by replacing $f$ with $f\circ U^{-1}$ while keeping $\ell$ fixed.
Conversely, by surjectivity, pairing any $f$ with two occupations related by a translation in $G$ yields equivalent configurations. The same holds when we pair any $\ell$ with $f$ and $f\circ U^{-1}$.
This separation of the translation and point group actions allows us to classify occupations and instantiations independently, with respective orbit sets $\mathcal L_G/G$ and $\mathcal{F}_G/\mathcal P$.
Every class in $\mathscr S_n$ can thus be represented by pairing an occupation class with an instantiation class, but the pair need not be unique.
Indeed, any two pairs representing the same class differ only by an automorphism $\alpha$ of $G$, which relabels the position classes without changing $c$, as $(\ell\circ\alpha^{-1})\circ(\alpha\circ f)=\ell\circ f$.
Grouping these pairs into orbits under the joint action of $\operatorname{Aut}(G)$, we obtain
\begin{equation}
    \mathscr S_n\cong\bigsqcup_{G\in\mathcal G_n}
    \frac{(\mathcal L_G/G)\times(\mathcal{F}_G/\mathcal P)}{\operatorname{Aut}(G)}.
    \label{eq:configuration-classes}
\end{equation}
On this basis, we establish a new framework for derivative structure enumeration.
As illustrated in the upper half of Fig.~\ref{fig:configuration-enumeration}, it starts from shared translation quotient structures and generates representatives by pairing the occupation and instantiation classes obtained independently.
Moreover, this framework offers flexibility in algorithm design, as we can enumerate the joint orbits from either or both sides and apply suitable combinatorial methods to each subproblem.

Within this framework, we develop an occupation-first enumeration algorithm, illustrated in the lower half of Fig.~\ref{fig:configuration-enumeration}.
For each $G\in\mathcal G_n$, the action of $\operatorname{Aut}(G)$ partitions $\mathcal L_G/G$ into orbits.
When paired with all instantiation classes, occupation classes within the same orbit yield the same subset of $\mathscr S_n$, while distinct orbits yield disjoint subsets.
We therefore select one occupation class from each orbit, forming the set $\mathcal R_G$.
In this way, the potentially vast set of occupations can be generated and reduced entirely on $G$.
For each $x=[\ell]\in\mathcal R_G$, the stabilizer $K_x$ (the subgroup of automorphisms fixing $x$) partitions $\mathcal{F}_G/\mathcal P$ into orbits.
When paired with $x$, two instantiation classes yield the same element of $\mathscr S_n$ if and only if they lie in the same orbit.
We then select one instantiation class from each orbit, forming the set $\mathcal M_x$.
Since each $K_x$ is a subgroup of $\operatorname{Aut}(G)$, the number of distinct $K_x$ is bounded in terms of $G$ alone.
The set $\mathcal M_x$ can thus be computed once per distinct subgroup encountered and reused across the corresponding occupation classes.
Finally, pairing each $x\in\mathcal R_G$ with all instantiation classes in $\mathcal M_x$, we obtain exactly one representative per equivalence class.

\begin{figure}[t!]
    \centering
    \includegraphics[width=\columnwidth]{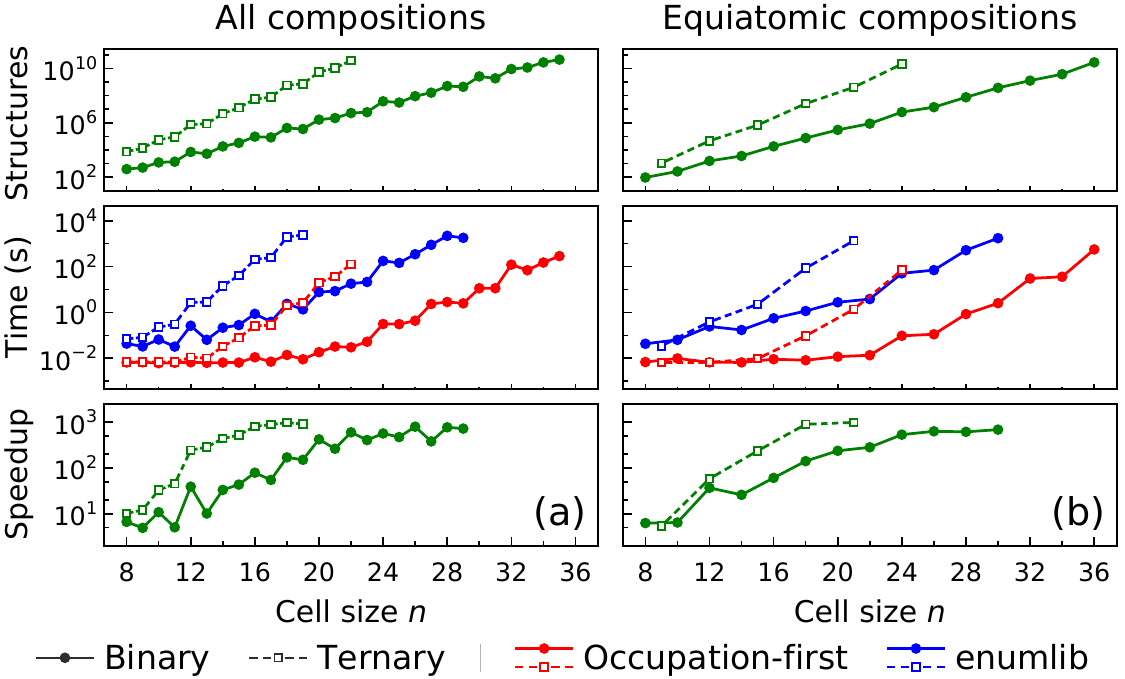}
    \caption{Performance of our occupation-first enumeration algorithm. For binary and ternary systems on the FCC lattice, the benchmarks cover (a) all compositions and (b) equiatomic compositions. From top to bottom, the rows show the number of inequivalent derivative structures, the single-core runtime, and the speedup over enumlib, all versus cell size~$n$.}
    \label{fig:enumeration-performance}
\end{figure}

To assess the performance of our occupation-first algorithm, we compare it with enumlib~\cite{Hart2008,Morgan2017,Enumlib}, a widely used code that first enumerates inequivalent superlattices.
Figure~\ref{fig:enumeration-performance} summarizes the results of single-threaded benchmarks on an Intel Xeon Platinum~8378C processor.
For multicomponent systems under different composition constraints, our algorithm consistently outperforms enumlib, with speedups approaching three orders of magnitude.
This computational efficiency enables us to generate a complete set of more than 20~billion inequivalent derivative structures in less than 10~minutes on a single CPU core.
Such performance extends the practical reach of derivative structure enumeration to larger primitive cells and to systems with more atomic species.

To facilitate a more comprehensive search for metastable phases, we combine the algorithm with
a surrogate model to screen for low-energy configurations at different compositions on a given
parent lattice.
For Au--Cu alloys on a face-centered cubic (fcc) parent lattice, we enumerate all 5,036,033,532,855
inequivalent configurations with $1\leq n\leq40$ sites per primitive cell.
We use a cluster expansion (CE) model~\cite{Sanchez1984} with a constituent strain
energy correction~\cite{Ozolins1998,Jia2026} to predict the formation energy
per atom of each configuration.
From these energies, we construct the lower convex hull.
The energy above the hull, $\Delta E$, is defined as the difference between a configuration's
formation energy per atom and the hull energy at the same composition.

\begin{figure}[t!]
    \centering
    \includegraphics[width=\columnwidth]{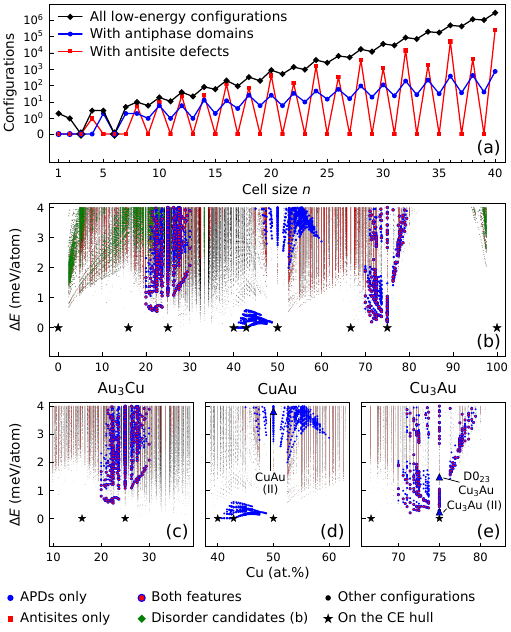}
    \caption{%
        Low-energy Au--Cu configurations ($1\leq n\leq40$,
        $0\leq\Delta E<4~\mathrm{meV/atom}$).
        (a) Counts by category versus the number of sites $n$ per primitive cell.
        (b) Energy above the hull versus Cu content.
        (c)--(e) Enlargements near Au$_3$Cu, CuAu, and Cu$_3$Au over the ranges 10--38.5,
        38.5--63, and 66--81~at.\,\% Cu, respectively, based on the experimental phase
        diagram and structure table~\cite{Okamoto1987}.
        CuAu~(II), Cu$_3$Au~(II), and D0$_{23}$-type Cu$_3$Au lie 3.81, 0.23, and
        $1.48~\mathrm{meV/atom}$ above the hull, respectively.%
    }
    \label{fig:au-cu}
\end{figure}

We identify 6,541,063 low-energy configurations with $\Delta E<4~\mathrm{meV/atom}$ and
analyze their structural features.
At stoichiometry, periodic arrangements of antiphase domains (APDs) can give rise to
long-period ordered structures~\cite{Okamura1968}.
Away from stoichiometry, ordered alloys may contain APDs, antisite defects, or
both~\cite{Kataoka1979,Johnson1992}.
To identify these features, we compare site occupations in each configuration with those in
ideal ordered structures on the same fcc lattice.
The total number of low-energy configurations increases with $n$ [Fig.~\ref{fig:au-cu}(a)].
The same trend is observed for configurations containing APDs and for those containing
antisite defects.
Configurations with $33\leq n\leq40$ account for 96.90\% of all low-energy configurations.

Figure~\ref{fig:au-cu}(b) plots $\Delta E$ versus Cu content for low-energy configurations with
different structural features.
Near the compositions of Au$_3$Cu, CuAu, and Cu$_3$Au
[Figs.~\ref{fig:au-cu}(c)--\ref{fig:au-cu}(e)], we find configurations matching all five ordered
structures tabulated by Okamoto~\emph{et~al.}~\cite{Okamoto1987} in their assessment of
the Au--Cu phase diagram.
The hull vertices at these three stoichiometric compositions correspond to L1$_2$-type
Au$_3$Cu~($n=4$), L1$_0$-type CuAu~(I)~($n=2$), and L1$_2$-type Cu$_3$Au~(I)~($n=4$).
CuAu~(II)~($n=20$) and Cu$_3$Au~(II)~($n=28$) are long-period antiphase structures based on
CuAu~(I) and Cu$_3$Au~(I), respectively.
We also find an Au$_2$Cu$_6$ configuration~($n=8$) with a periodic arrangement of APDs.
It corresponds to the metastable D0$_{23}$-type Cu$_3$Au phase observed by
Sarkar~\emph{et~al.}~\cite{Sarkar2005} at the interfaces of Au/Cu multilayers
[Fig.~\ref{fig:au-cu}(e)].

We exclude the previously identified ordered structures containing APDs or antisite defects.
For each remaining low-energy configuration with $16\leq n\leq40$, we compare its cluster
correlation functions with those of a perfectly random alloy at the same
composition~\cite{VanDeWalle2013}.
We thus identify 244,795 low-energy configurations with signatures of chemical disorder.
This result is consistent with the experimental Au--Cu phase diagram~\cite{Okamoto1987},
which shows a disordered solid solution at higher temperatures.
These configurations are candidates for representing the disordered (Au,~Cu) solid solution
[Fig.~\ref{fig:au-cu}(b)].

Experiments show that Au--Cu alloys exhibit chemical short-range order (SRO) in the disordered
phase.
Taking $n=32$ as an example, we extend the $\Delta E$ window to
$10~\mathrm{meV/atom}$.
At the CuAu composition, we find a candidate disordered configuration whose
first-nearest-neighbor Warren--Cowley parameter~$\alpha_1$ is close to the experimental
value~\cite{Metcalfe1975}.
When we extend the window further to $18~\mathrm{meV/atom}$, we also find a candidate
disordered configuration at the Cu$_3$Au composition whose~$\alpha_1$ falls within the
experimental range~\cite{Butler1989}.

In conclusion, we have developed a new framework for derivative structure
enumeration via translation quotient structures.
The conventional framework first identifies inequivalent
superlattices~\cite{Hart2008,Hart2009}.
We start from the relatively few quotient structures they share.
Each configuration decomposes into an occupation and an instantiation.
This allows us to treat translations and point group operations independently
and to choose among pairing strategies.
Our occupation-first algorithm generates and reduces occupations only once
per quotient structure, avoiding redundant calculations across superlattices.
Together, the shared structures and the separation of symmetry actions
substantially reduce its computational cost.
In a benchmark covering all compositions, our occupation-first algorithm generated
all 585,266,692 symmetry-inequivalent configurations in about 2~s on a single CPU
core, a roughly 970-fold speedup over enumlib~\cite{Enumlib}.
Faster enumeration can alleviate a computational bottleneck at the outset of
crystal structure prediction~\cite{IntroOA234}, allowing researchers to consider
more candidate configurations when searching systematically for stable and
metastable phases in complex systems.
The focus can then shift from generating candidate configurations to simulating
their physical properties and experimentally validating the predicted structures.
We rapidly enumerated the full set of over $5\times 10^{12}$ symmetry-inequivalent
fcc Au--Cu configurations for $1\leq n\leq 40$ and screened them using a cluster
expansion~\cite{Jia2026}.
For $\Delta E<4~\mathrm{meV/atom}$, we recovered all five ordered structures
reported in the experimental phase diagram~\cite{Okamoto1987} and identified
candidate configurations for the disordered solid solution.
With a suitable surrogate model, our method can select low-energy structures
across alloy compositions, including those with antiphase domains, antisite
defects, or chemical short-range order.
These configurations can serve as training samples for both machine learning
interatomic potentials~\cite{IntroOA038} and generative models for the inverse
design of atomic structures~\cite{Yong2024,Zeni2025}.

\bigskip
\textit{Acknowledgments}---This work was supported by Advanced Materials-National Science and Technology Major Project (2025ZD0618402), Yunnan Provincial Key Research and Development Program (202403AA080016), Funding of National Key Laboratory of Computational Physics, and the Fundamental Research Funds for the Central Universities of China.

\textit{Data availability}---There are no publicly available research data or software supporting this manuscript. Requests for further information or data should be sent to the authors.

\end{document}